# Reshaping of attosecond x-ray pulses in thin crystals

**Ivan P. Christov**

*Physics Department, University of Sofia, 1164-Sofia, Bulgaria*

Abstract

A method for reshaping and control of the duration of attosecond x-ray pulses in thin crystals is proposed. The finite width of the reflection and transmission curves around the Bragg angle allows one to engineer Fabry-Perot type of filters for the generation of large variety of attosecond pulse-shapes. The method considered here can be used to manipulate attosecond pulses produced by high-harmonic generation, and also for shorter wavelengths for attosecond pulses from x-ray free-electron lasers. X-ray pulses with controllable amplitude and phase may find useful applications in the newly emerging area of attosecond time-resolved spectroscopy.

Sub-femtosecond pulses of soft x-rays are becoming increasingly important in the study of elementary processes of physics and chemistry. Such short pulses can address the energies and the characteristic times of electronic excitations and thus they can allow tracing of the electronic motion and electronic relaxation (such as inner-shell dynamics) in atoms and molecules, the electron–electron correlation effects in matter, etc[1,2]. High-order harmonic generation (HHG) is currently the most successful method that can supply attosecond pulses. Since the harmonic comb spans hundreds of harmonic orders, its time counterpart consists of a series of x-ray pulses with extremely high repetition rate. Therefore, feasible methods to generate isolated attosecond pulses have been proposed [3]. Since the conversion efficiency of HHG is low, guided geometry has been used to increase that efficiency, and to improve the space and time coherence of the x-ray emission[4,5]. In this way, ultra-broadband soft x-rays with space and time coherence that can surpass significantly those of the synchrotrons can be obtained by top-of-table laser systems. Recent experiments confirmed the generation of single attosecond x-ray pulses[6,7]. Other proposals to generate coherent ultashort-duration x-rays include the use of x-ray free electron lasers[8].

In the case of high harmonic generation a single x-ray attosecond pulse is generated close to the peak of the laser pulse during only one half-cycle of the optical wave, and therefore its phase is almost flat (it is transform limited). This is not the case when high harmonic generation occurs in the field of a multi-cycle (longer than 10 fs) laser pulse where the x-ray pulse acquires parabolic time phase [9]. However, for specific applications, e.g. where time resolved complex dynamics is of interest, appropriately shaped isolated attosecond pulses may be needed, similarly to the widely used visible pulse-shaping techniques[10]. In this Letter a method to reshape attosecond x-ray pulses by using thin crystals is proposed.

In the x-ray domain the index of refraction of the materials $n=1-\delta+i\beta$ deviates from 1 with an amount of $\delta \sim 10^{-6}$. Here $\delta=r_e N\lambda^2/2\pi$, where $N$ is the electron density, $r_e$ is the classical electron radius, and $\beta$ describes the linear absorption[11]. That extremely weak interaction of the x-rays with matter makes it difficult to apply the standard visible-range methods for pulse shaping to control the duration and time profile of the coherent x-ray pulses. Instead, methods that are based on multiple interference effects can be used. For example, Brag reflection optics has been successfully used for manipulation of picosecond and sub-picosecond duration x-ray pulses produced by synchrotrons with typical energy of several keV ($\lambda \sim 1$Å)[12-15]. On the other hand, HHG-based soft x-ray sources are supplying coherent x-rays that are now approaching the important range of 2 keV [16], which corresponds to the inter-atomic spacing in most crystals, typically ~5 Å. Also, since the wavelength of HHG sources is closer to the electronic resonances of the atoms, these wavelengths experience higher dispersion and loss as they propagate trough the materials. A simple estimation gives for the characteristic length for pulse broadening (dispersion length) $L_d=T^2/2k$, where $k=(n-1)\lambda/\pi c^2$ is the parameter of group velocity dispersion, and $T$ is the pulse duration. For example, for silicon crystal one obtains $L_d = 30\ cm$ for pulse with duration $T=300$ as at wavelength $\lambda=5\ Å$, while the absorption length is found to be $L_a=2.6\ \mu m$. Hence for x-ray attosecond pulses we have $L_d>>L_a$. Another important parameter which characterizes the scattering of x-rays under Bragg conditions is the extinction length $L_{ext}=\lambda sin(\theta_b)/[\pi(\chi_h\chi_h)^{0.5}]$, where $\theta_b$ is the Bragg angle and $\chi_h$ is the crystal susceptibility for the diffracted wave[17]. Typically, for silicon we have $L_{ext}=1.5\ \mu m$. The above inequalities clearly suggest that Bragg incidence on micron and sub-micron crystal layers could make possible to efficiently reshape x-ray attosecond pulses because the pulse length becomes comparable to the extinction length. Since the susceptibility of the crystals for soft x-rays exceeds by an order of magnitude that for synchrotron radiation, the characteristic thickness of the structures used for pulse shaping can be hundreds of nanometers.

In order to model x-ray diffraction of attosecond pulses from crystals, time-dependent dynamical diffraction theory can be used. Since no nonlinear effects are considered, the behavior of the electromagnetic field inside the crystal can be determined by solving a set of first-order linear equations, which are derived from Maxwell’s equations for the complex amplitudes of the incident $D_0(\mathbf{r},t)$ and diffracted $D_h(\mathbf{r},t)$ waves (see also Refs.18,19) :

$$
\begin{aligned}
\frac{\partial D_0}{\partial T} &= -\boldsymbol{\beta}_0 \bullet \nabla D_0 - \frac{i\pi}{\lambda}\left(\chi_0 D_0 + \chi_h D_h\right) \\
\frac{\partial D_h}{\partial T} &= -\boldsymbol{\beta}_h \bullet \nabla D_h - \frac{i\pi}{\lambda}\left(\chi_{-h} D_0 + \chi_0 D_h - \alpha_h D_h\right)
\end{aligned}
\tag{1}
$$

where $T=ct$, $\chi_0$ and $\chi_h$ are the zero and $h$ $(-h)$ Fourier components of the electric susceptibility of the crystal, $\alpha_h = 4\sin(\theta_b)\left[\sin(\theta_b) - \sin(\theta)\right]$; $\theta$ is the angle of incidence, and $\theta_b$ is the Bragg angle. In equations (1) $\boldsymbol{\beta}_0$ and $\boldsymbol{\beta}_h$ are the unit vectors in the directions of propagation of the incident and the diffracted waves, respectively. In fact, Eqs.1 can be considered as time dependent version of the well known Takagi-Taupin equations widely used for modeling of x-ray propagation in perfect and strained crystals[17]. By choosing appropriate values for $\boldsymbol{\beta}_0$ and $\boldsymbol{\beta}_h$ in Eqs.1, one can model Bragg and Laue cases, under certain symmetry conditions.

In the calculations here a 330 attosecond x-ray pulse at wavelength $\lambda=5$ Å is assumed to fall under Bragg angle on the crystal surface. Figure 1a shows the spectrum of the incident pulse together with the reflection and absorption profiles for 3 μm thick GaAs(111) crystal as calculated by solving numerically Eqs.1 for symmetric Bragg geometry. The Bragg condition has been used to transfer the angular dependence in Eq.1 into frequency. It is seen from Fig.1a that the spectrum of the attosecond pulse is much broader than the reflection curve of the crystal (the Darwin-Prince curve[17]). Therefore, the propagation of the attosecond pulse through the crystal can be considered to be similar to the propagation of a weak short pulse through two-level resonant atomic medium, where the role of the resonant frequency is played by the Bragg frequency. It is known that the resonant propagation is accompanied by reshaping of the pulse, where the pulse develops oscillations in accordance with the small area theorem[20]. In case of Bragg diffraction, the soft-x-ray attosecond pulse evolves as shown in Fig.1b. The transmitted intensity shows a double-peak structure which results from the “resonant” dispersion due to the periodic structure of the crystal. The reflected signal (dashed line in Fig.1b) decays away in about 5 fs, which is consistent with the Fourier transform of the reflection curve in Fig.1a, while its leading front is much steeper and is determined by the scattering of the leading front of the incident pulse from a thin layer close to the crystal surface. It is important to note that in this regime stronger pulse shaping is expected when thicker crystal is used, which however leads to significant absorption of the pulse energy for propagation distances greater than $L_a$.

Another interesting regime for pulse shaping is offered by the reflection and the transmission of attosecond pulses in planar multi-layered structures. One advantage when using multi-layers is that the different index of refraction of the subsequent layers may lead to dispersion and absorption curves which are much broader than those for a single perfect crystal. Besides that, when the material and the thickness of each individual planar crystal are appropriately chosen, controllable dispersion and absorption can be achieved for spectral range that coves almost all spectral components of the attosecond pulse. As an example, Fig.2a shows the initial pulse spectrum together with the reflection and transmission curves for a planar structure that consists of 10 layers of 300 nm thick GaAs/AlAs crystals. It is seen that both transmission and absorption curves are strongly modulated that is due to the overlap of the two closely spaced Darwin curves of the two materials. In this way, transmission and reflection of different groups of frequencies can be favored by this structure, similarly to the operation of the standard pulse shaping apparatus which use transmission and phase masks[10]. In time domain (Fig.2b) well localized post-pulses for both the transmitted and the reflected radiation are observed. The time interval between the main pulse and the post-pulses can be controlled further by adjusting the parameters of the multilayer or by applying strain to the crystal lattice.

The x-ray diffraction in Laue geometry is also of interest for ultrashort pulse shaping. One advantage when working in Laue geometry is that the transmitted and the reflected pulses propagate in the same direction with almost the same velocity within the crystal. Therefore they may interact over longer distances through the induced coherent linear polarization of the medium. That improves, in particular, the depth of modulation in the transmission and the reflection curves as shown in Fig.3a, in comparison with the Bragg case for the same parameters (Fig.2a). As a result, in time domain the transmitted pulse consist of a series of regular attosecond pulses (Fig.3b). At the same time, the reflected pulse may acquire almost rectangular shape with duration of a few femtoseconds.

In conclusion, it is shown here that an effective reshaping and control of the duration of attosecond pulses in thin crystals in Bragg and Laue geometries can be achieved. The use of multilayered structures allows one to tailor the x-ray pulses by using a variety of transmission and reflection functions in the frequency domain. Additional fine control of the pulse shape can be accomplished by straining the crystal, e.g. by applying deformation to the crystal lattice or by locally heating the crystal. Control over the phase of the x-ray radiation is also possible, that could allow pulse chirping and/or compression in the attosecond time domain.

Support for this research from the National Science Fund of Bulgaria under contract WUF-02-05 is gratefully acknowledged.

# References

1. T. Brabec and F. Krausz, Rev. Mod. Phys. **72**, 545 (2000).
2. D.A. Reis, P.H. Bucksbaum, M.F. DeCamp, Radiation Physics and Chemistry **70**, 605 (2004).
3. I. P. Christov, M. M. Murnane, H. K. Kapteyn, Phys. Rev. Lett. **78**, 1251 (1997).
4. I. P. Christov, J. Opt. Soc. Am. B **18**, 1877 (2001).
5. A. Paul, R.A. Bartels, R. Tobey, H. Green, S. Weiman, I.P. Christov, M.M. Murnane, H.C. Kapteyn, S. Backus, Nature **421**, 51 (2003).
6. M. Hentschel, R. Kienberger, Ch. Spielmann, G. A. Reider, N. Milosevic, T. Brabec, P. Corkum, U. Heinzmann, M. Drescher, and F. Krausz, Nature **414**, 511 (2001).
7. T. Sekikawa, A. Kosuge, T. Kanai, and S. Watanabe, Nature **432,** 605 (2004).
8. A. A. Zholents and W. M. Fawley, Phys. Rev. Lett. **92**, 224801 (2004).
9. K. J. Schafer and K. C. Kulander, Phys. Rev. Lett. **78**, 638 (1997).
10. A. M. Weiner, Progress in Quantum Electronics **19**, 161 (1995).
11. D. Atwood, *Soft X-Ray and Extreme Ultraviolet Radiation* (Cambridge University Press 1999).
12. C. Rischel, A. Rousse, I. Uschmann, P. A. Albouy, J. P. Geindre, P. Audebert, J. C. Gauthier, E. Forster, J. L.Martin, and A. Antonetti, Nature **390**, 490 (1997).
13. J.S. Wark, A.M. Allen, P.C. Ansbro, P.H. Bucksbaum, Z. Chang, M. DeCamp, R.W. Falcone, P.A. Heimann, S.L. Johnson, I. Kang, H.C. Kapteyn, J. Larsson, R.W. Lee, A.M. Lindenberg, R. Merlin, T. Missalla, G. Naylor, H.A. Padmore, D.A. Reis, K. Scheidt, A. Sjoegren, P.C. Sondhauss, M. Wulff, Proc. SPIE **4143**, 26 (2000).
14. B.W. Adams, Rev.Sci.Instrum. **73**, 1632 (2001).
15. P. H. Bucksbaum and R. D. Merlin, Solid State Comm. **111**, 535 (1999).
16. J. Seres, E. Seres, A. J.Verhoef, G. Tempea, C. Streli, P.Wobrauschek, V. Yakovlev, A. Scrinzi, C. Spielmann, F. Krausz, Nature **433**, 596 (2005).
17. A. Authier, *Dynamical Theory of X-Ray Diffraction* (Oxford Science Publications, 2001)
18. H. He and J. S. Wark, 45 (1993).
19. F. N. Chukhovskii and E. Förster, Acta Cryst. **A51**, 668 (1995).
20. M. D. Crisp, Phys. Rev. A **1**, 1604 (1970).

# References (with the titles)

1. T. Brabec and F. Krausz, “Intense few-cycle laser fields: Frontiers of nonlinear optics,” Rev. Mod. Phys. **72**, 545 (2000).

2. D.A. Reis, P.H. Bucksbaum, M.F. DeCamp, “Ultrafast x-ray physics,” Radiation Physics and Chemistry **70**, 605 (2004).

3. I. P. Christov, M. M. Murnane, H. K. Kapteyn, “High-Harmonic Generation of Attosecond Pulses in the “Single-Cycle” Regime,” Phys. Rev. Lett. **78**, 1251 (1997)

4. I.P. Christov, “Control of high harmonic and attosecond pulse generation in aperiodic modulated waveguides,” J. Opt. Soc. Am. B **18**, 1877 (2001)

5. A. Paul, R.A. Bartels, R. Tobey, H. Green, S. Weiman, I.P. Christov, M.M. Murnane, H.C. Kapteyn, S. Backus, “Quasi-phase-matched generation of coherent extreme-ultraviolet light,” Nature **421**, 51 (2003).

6. M. Hentschel, R. Kienberger, Ch. Spielmann, G. A. Reider, N. Milosevic, T. Brabec, P. Corkum, U. Heinzmann, M. Drescher and F. Krausz, “Attosecond metrology,” Nature **414**, 511 (2001).

7. T. Sekikawa, A. Kosuge, T. Kanai and S. Watanabe, “Nonlinear optics in the extreme Ultraviolet,” Nature **432,** 605 (2004).

8. A. A. Zholents and W. M. Fawley, “Proposal for Intense Attosecond Radiation from an X-Ray Free-Electron Laser,” Phys. Rev. Lett. **92**, 224801 (2004).

9. K. J. Schafer and K. C. Kulander, “High Harmonic Generation from Ultrafast Pump Lasers,” Phys. Rev. Lett. **78**, 638 (1997).

10. A. M. Weiner, "Femtosecond Optical Pulse Shaping and Processing," Progress in Quantum Electronics **19**, 161 (1995).

11. D. Atwood, *Soft X-Ray and Extreme Ultraviolet Radiation* (Cambridge University Press 1999).

12. C. Rischel, A. Rousse, I. Uschmann, P. A. Albouy, J. P. Geindre, P. Audebert, J. C. Gauthier, E. Forster, J. L.Martin, and A. Antonetti, “Femtosecond time-resolved X-ray diffraction from laser-heated organic films”, Nature **390**, 490 (1997)

13. J.S.Wark, A.M. Allen, P.C. Ansbro, P.H. Bucksbaum, Z. Chang, M. DeCamp, R.W. Falcone, P.A. Heimann, S.L. Johnson, I. Kang, H.C. Kapteyn, J. Larsson, R.W. Lee, A.M. Lindenberg, R.

Merlin, T. Missalla, G. Naylor, H.A. Padmore, D.A. Reis, K. Scheidt, A. Sjoegren, P.C. Sondhauss, M. Wulff, “Femtosecond X-ray diffraction: experiments and limits,” in *X-ray FEL Optics and Instrumentation*, D. M. Mills, H. Schulte Schrepping, J. R. Arthur, eds., Proc. SPIE **4143**, 26 (2000)

14. B. W. Adams, “Manipulation and detection of x rays on the femtosecond time scale,” Rev. Sci. Instrum. **73**, 1632 (2001)

15. P. H. Bucksbaum and R. D. Merlin, “The phonon Bragg switch: A proposal to generate sub-picosecond x-rays pulses,” Solid State Comm. **111**, 535 (1999).

16. J. Seres, E. Seres, A. J.Verhoef,G. Tempea, C. Streli, P.Wobrauschek,V. Yakovlev, A. Scrinzi, C. Spielmann, F. Krausz, “Source of coherent kiloelectronvolt X-rays,” Nature **433**, 596 (2005)

17. A. Authier, *Dynamical Theory of X-Ray Diffraction* (Oxford Science Publications, 2001)

18. H. He and J. S. Wark, "Sub-picosecond X-ray diffraction", Annual Report SERC Rutherford Appleton Laboratory,” 45 (1993)

19. F. N. Chukhovskii and E. Förster, "Time dependent X-ray Bragg diffraction," Acta Cryst. **A51**, 668 (1995)

20. M. D. Crisp, “Propagation of small-area pulses of coherent light through a resonant medium,” Phys. Rev. A **1**, 1604 (1970)

# Figure captions

**Figure 1:** Transmission and reflection of a 330 attoseconds pulse at $\lambda=5$ Å from 3 μm thick GaAs crystal in symmetric Bragg geometry: (a) - in the spectral domain, pulse spectrum - doted line; reflection curve - dashed line; transmission curve – solid line; (b)-in time domain, transmitted pulse – solid line, reflected pulse – doted line. The horizontal axis in (a) represent the deviation from the Bragg angle converted to frequency.

**Figure 2:** Transmission and reflection of 330 attosecond pulse from planar multilayer which consists of 10 layers of 300 nm thick GaAs/AlAs crystals. The curves in (a) and (b) are as in Fig.1.

**Figure 3:** Transmission and reflection of 330 attosecond pulse from planar multilayer with the same parameters as in Fig.2, but for symmetric Laue diffraction.

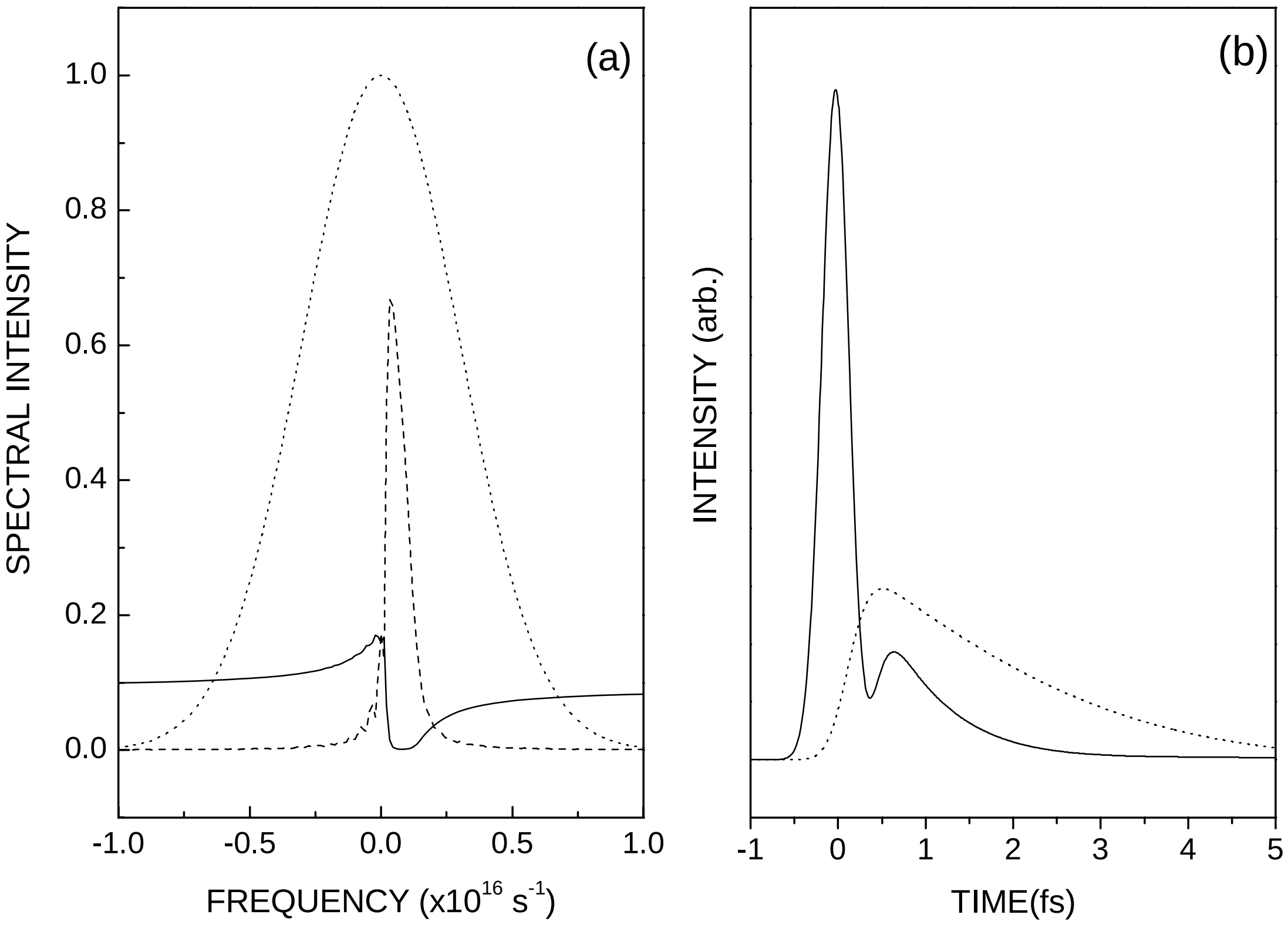

Christov, Opt.Lett., Figure 1

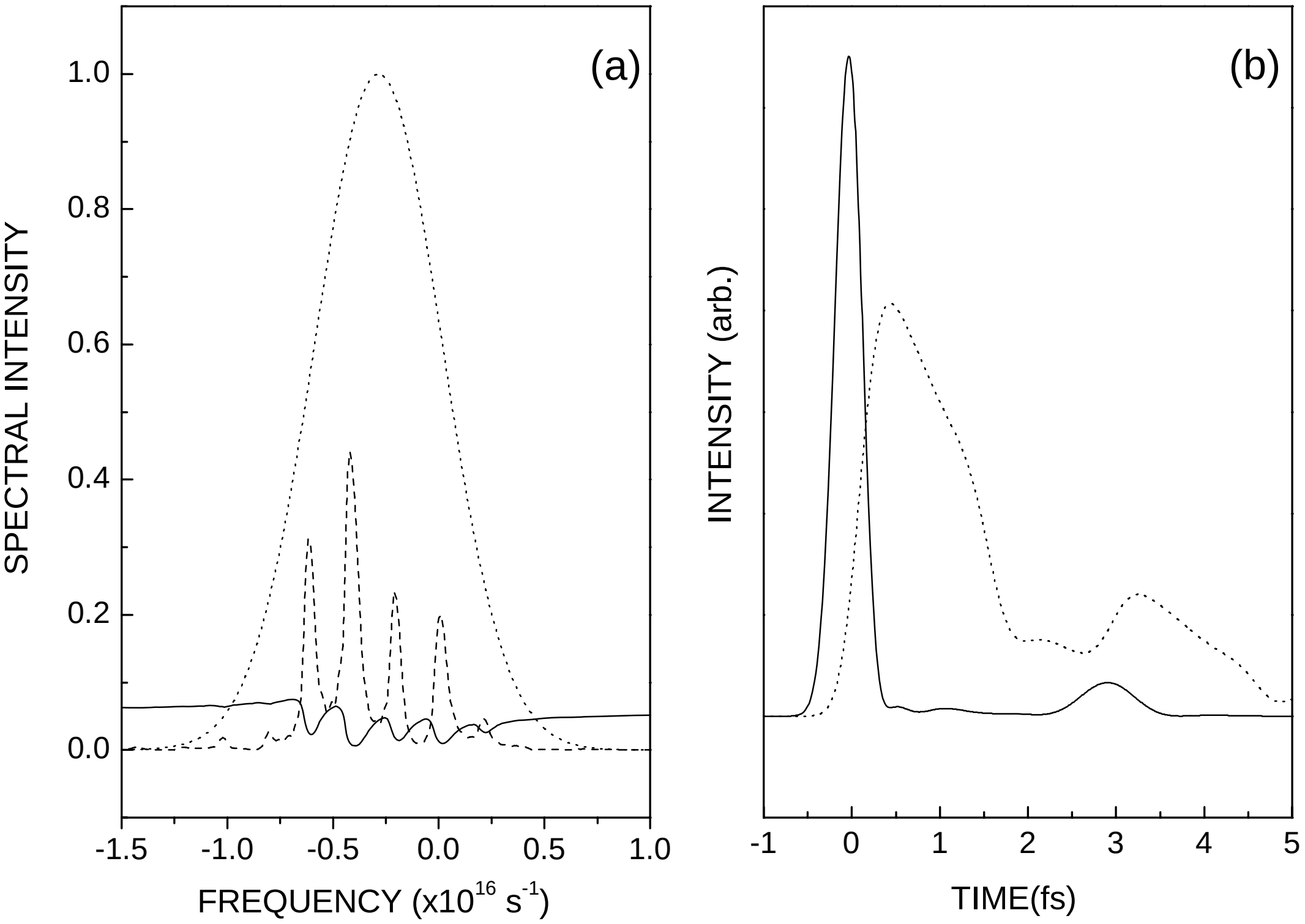

Christov, Opt.Lett., Figure 2

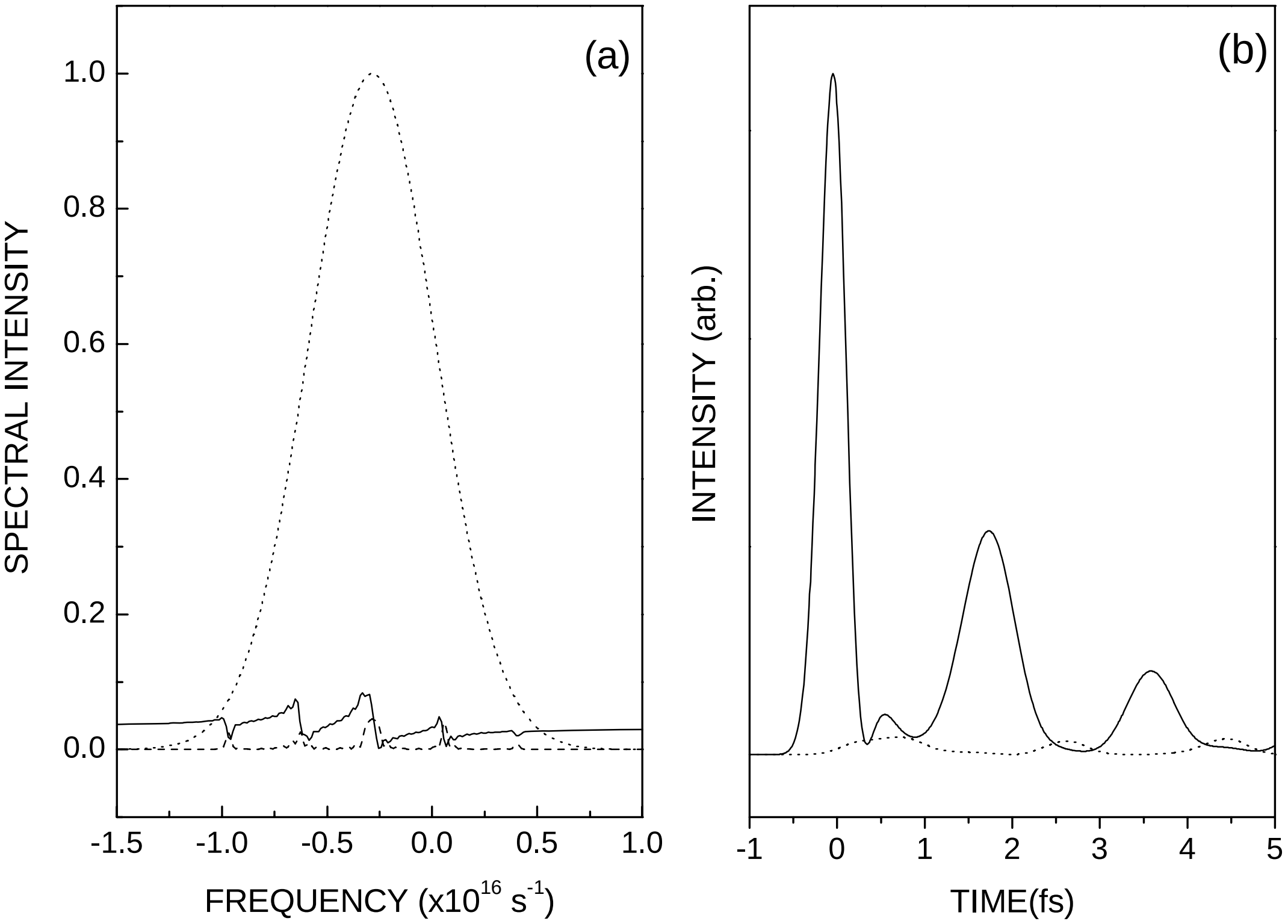

Christov, Opt.Lett., Figure 3